\documentclass[sigconf,nonacm]{acmart}

\usepackage{booktabs}
\usepackage{tabularx}

\begin{document}

\title{HALO: Privileged Access Management for Disconnected Maritime Operational Technology}

\author{Andrew Kurtz}
\affiliation{%
  \institution{Independent Researcher}
  \country{USA}}
\email{andrewkurtz@acm.org}

\begin{abstract}
Modern Privileged Access Management (PAM) has changed considerably, advancing from static credential vaulting toward Zero Standing Privileges (ZSP) and Just-in-Time (JIT) access models. Despite this evolution, PAM architectures share an important and largely unexamined assumption: continuous, reliable connectivity to a central policy authority. This assumption tends to fail across a class of operational environments defined by Denied, Degraded, Intermittent, or Limited (DDIL) connectivity, and it fails there as a structural operating condition. Commercial maritime vessels can lose connectivity with shore during open-ocean transit. To my knowledge, no peer-reviewed PAM framework addresses this class of environments.

HALO (Hierarchical Access with Local Autonomy) is a PAM framework designed specifically for DDIL IoT and OT environments. HALO extends ZSP and JIT principles through a hierarchical architecture comprising a Central Vault Authority (CVA) and distributed Satellite PAM Nodes (SPNs). SPNs operate as locally scoped, time-bounded privilege authorities during disconnection, then reconcile with the CVA upon reconnect. I specify the HALO trust delegation model, define the offline-first privileged credential lifecycle, and address the policy reconciliation problem that arises at reconnection boundaries. I illustrate the framework with one use case, commercial maritime shipboard IoT and OT governance, and map it to IMO MSC-FAL.1/Circ.3 and IACS UR E26 and E27. HALO is presented as a design; it has not yet been implemented or evaluated empirically.
\end{abstract}




\maketitle

\section{Introduction}

The history of Privileged Access Management is one of progressive tightening. Traditional PAM practice was built around static accounts and vaults~\cite{r01}. The current generation pursues Zero Standing Privileges (ZSP): every identity, human or machine, begins each access event with zero entitlements~\cite{r02}. Just-in-Time (JIT) access is primarily a provisioning mechanism, on which ZSP builds~\cite{r02}: privileged rights are granted only when needed, for a limited period, and revoked automatically when the task completes~\cite{r01}.

However, PAM architectures generally assume continuous, reliable connectivity to a central policy authority. In ZSP and JIT architectures, this authority must be reachable at the moment a privilege request is made. When it is not, the architecture has no defined behavior. Access is denied, operational workflows stall~\cite{r06}, and practitioners face a binary choice between security and continuity that the framework was never designed to arbitrate.

This assumption fails structurally in environments known as DDIL: Denied, Degraded, Intermittent, or Limited connectivity environments. A commercial vessel in open-ocean transit, beyond the reach of terrestrial communications infrastructure, can operate under DDIL conditions during a voyage (Section~\ref{sec:env}). As Section~\ref{sec:background} shows, the work closest to this problem stops short of a PAM framework for such environments.

HALO is my attempt to provide one. The contributions of this work are as follows:
\begin{itemize}
\item An analysis of ZSP and JIT failure modes under DDIL (policy engine unreachability, credential expiry under disconnection, rotation failure, audit gap accumulation, and revocation propagation failure), organized by a taxonomy of DDIL operating conditions.
\item The HALO framework: a hierarchical PAM architecture comprising a Central Vault Authority (CVA) and Satellite PAM Nodes (SPNs) that operate as locally scoped, time-bounded privilege authorities under disconnection, with a reconciliation protocol for re-establishing CVA authority upon SPN reconnection.
\item A maritime instantiation: shipboard IoT and OT governance aligned to IMO MSC-FAL.1/Circ.3 and IACS UR E26 and E27.
\end{itemize}

\section{Background and Related Work}
\label{sec:background}

\subsection{The Evolution of Privileged Access Management}

Privileged Access Management responds to a simple observation. Privileged accounts (those with administrative, root, or otherwise elevated access to critical systems) carry considerably more risk than non-privileged accounts~\cite{r03}. Traditional PAM solutions addressed this through vaults~\cite{r01}: the centralized storage of privileged credentials in a tamper-proof safe, with routine rotation to limit password reuse and the monitoring and recording of privileged sessions, practices that vendor guidance still recommends~\cite{r03}. Standing privileges nevertheless remained common: administrators often held always-on rights to servers, databases, or network devices~\cite{r01}. Role-Based Access Control (RBAC), in the standard proposed by Ferraiolo et al., provided a principled way to organize entitlements around roles rather than individuals~\cite{r04}.

The current generation of PAM pursues a more radical goal: the elimination of standing privilege as a design primitive. The Zero Trust model of information security was introduced in 2010 in Kindervag's Forrester Research report~\cite{r05}. A decade later, NIST published an abstract definition of zero trust architecture in Special Publication 800-207~\cite{r06}. Within this broader Zero Trust architecture, the principle of Zero Standing Privileges is that no identity, human or non-human, should hold persistent elevated access, and that all privileged operations should be conducted through ephemeral, on-demand authorization events~\cite{r01,r02}.

What is absent from this otherwise progressive trajectory is an architecture for the class of operating environments in which the central policy authority required for JIT provisioning and ZSP enforcement is intermittently or structurally unavailable. NIST notes that an inability to reach the policy components impairs the workflow, and lists the effect of an unreachable component as a research need~\cite{r06}.

\subsection{IoT and OT Access Control}

Ragothaman et al. provide a broad survey of access control in the IoT~\cite{r07}. The survey notes that coherence across multiple policy administration points is a challenge for distributed architectures, and that access decisions should be possible when the connection to a central policy server fails. Jarosz, Wrona, and Zieli{\'n}ski have proposed LAAFFI, a distributed ledger-based protocol for authenticating and authorizing IoT devices across administrative domain boundaries, in which any ledger node can perform a check and respond, which increases resilience to the disconnection of some nodes~\cite{r08}. LAAFFI does not model the reconciliation problem that arises when a disconnected node has been operating with locally elevated authority and must re-synchronize with a central authority upon reconnection.

Some vendors serving the OT market have described the limits of standard PAM in isolated and DDIL environments. One vendor's published analysis notes that most PAM solutions require a cloud connection, which leaves them ``unable to support the on-premises, isolated, and legacy-based systems that tend to characterize OT environments''~\cite{r09}. Another similarly reports that industry analysts find IT remote PAM tools often lack capabilities including ``[o]peration in disconnected, intermittent, or low-bandwidth (DDIL) environments''~\cite{r10}. A third describes offline access to vaulted credentials for vendors and contractors working in air-gapped environments~\cite{r11}. These approaches are operationally valuable, but they are proprietary and not peer reviewed. In the vendor material I reviewed, I have not found a published trust delegation model that bounds the scope of offline authority, an offline credential lifecycle specification, a tamper-evident local audit mechanism, or a defined reconciliation protocol for restoring central authority after disconnection. I reviewed one public source for each vendor and did not assess other product documentation.

The gap in the literature is therefore specific. I have not found a peer-reviewed framework that defines how to structure, enforce, and reconcile privileged access governance across a hierarchy of nodes when connectivity to a central authority cannot be guaranteed. The taxonomic methodology applied in HALO's DDIL classification (Section~\ref{sec:problem}) builds on the author's earlier co-authored work on an IoT security taxonomy~\cite{r12}.

\subsection{Maritime Cybersecurity}

Ships now integrate IoT devices, sensors and actuators, and networked information systems into their operations~\cite{r13}. The International Maritime Organization's MSC-FAL.1/Circ.3 provides high-level guidance on maritime cyber risk management~\cite{r14}. The BIMCO Cybersecurity Guidelines (version 5, 2024) extend this baseline with more operationally specific recommendations covering network segmentation, access control, incident response, and crew training~\cite{r15}. Neither addresses the specific architectural challenge of privileged access governance when shipboard systems are operating beyond reach of shore-based policy infrastructure.

A systematic review of the field found that cyber risk assessment and the development of systems for cyber security control made up over half of the studies considered, and listed tools for access management among topics for future research~\cite{r16}. Progoulakis et al. have examined cyber-physical systems security for maritime assets broadly, without specific treatment of DDIL privileged access governance~\cite{r17}. For new ships, the classification societies have gone further. IACS Unified Requirement E26 sets minimum requirements for the cyber resilience of ships, and Unified Requirement E27 does the same for on-board systems and equipment; Rev.1 of each is to be implemented on ships contracted for construction on or after 1 July 2024~\cite{r18,r19}. E26 requires least privilege for human users and states that, wherever possible, raised privileges are to be restricted to the moments when they are needed, for example by ``using only expiring privileges and one-time-use credentials''~\cite{r18}. Neither document specifies an architecture for doing so when privilege decisions depend on a shore-based authority that the ship cannot reach.

\subsection{Building Blocks and Prior Art}

The mechanisms HALO uses are known, and each has a literature. Restricted authority carried in a signed credential is the subject of SPKI authorization certificates~\cite{r20}, X.509 proxy certificates~\cite{r21}, and attribute certificates~\cite{r22}; the first two also provide for delegation. Macaroons add caveats that confine how, by whom, and in what context a credential can be used~\cite{r23}. The ACE-OAuth framework brings token-based authorization to constrained devices, where in most deployments the resource server can process an access token locally~\cite{r24}. HALO's delegation certificate (Section~\ref{sec:dc}) belongs to this family.

Disconnected operation followed by reconciliation is equally established. The Coda file system lets a client keep working from cached data while disconnected, moving between hoarding, emulation, and reintegration states~\cite{r25}, and Bayou manages update conflicts among weakly connected replicas~\cite{r26}. HALO's connectivity state machine and reconciliation protocol (Sections~\ref{sec:arch} and~\ref{sec:recon}) follow this pattern, applied to privilege state and audit records in place of file data.

For audit, Schneier and Kelsey show how a machine that may later be captured can keep a log whose earlier entries the attacker cannot undetectably modify or destroy, by hashing the authentication key forward after each entry~\cite{r27}. Ma and Tsudik give forward-secure aggregate schemes that need no online trusted third party or secure hardware~\cite{r28}. Break-glass extensions to access control models provide a controlled override of policy for emergencies~\cite{r29}.

The contribution of this paper is therefore the composition. What I have not found is these mechanisms combined into a specified privileged access lifecycle, with a reconciliation step, for disconnected operational technology.

\section{The DDIL PAM Problem}
\label{sec:problem}

\subsection{Taxonomy of DDIL Operating Conditions}

The term DDIL (Denied, Degraded, Intermittent, or Limited) appeared in U.S. Joint Staff concept documents by 2015~\cite{r30}. This military framing does not distinguish between causes of connectivity failure, a distinction that matters for PAM architecture. I therefore introduce a three-type DDIL taxonomy organized by the cause of disconnection (Table~\ref{tab:taxonomy}). A Type I (Environmental) condition arises from geographic remoteness, absent infrastructure, atmospheric degradation, or other environmental factors that no party controls. Commercial maritime operations are the primary Type I domain. This paper develops the Type I maritime case only.

\begin{table*}
\caption{DDIL Operating Condition Taxonomy}
\label{tab:taxonomy}
\small
\begin{tabularx}{\textwidth}{lXllX}
\toprule
Type & Origin & Predictability & Primary Domain & Reconnection Certainty \\
\midrule
I: Environmental & Geographic / atmospheric & Statistical & Maritime & High: returns to coverage area \\
II: Structural / Physical & Physical laws & Deterministic & Space & High: orbital schedule \\
III: Adversarial / Ordered & Adversary action / emission control (EMCON)~\cite{r31} & Low to none & Military IoT & Low to none: infrastructure may be degraded \\
\bottomrule
\end{tabularx}
\end{table*}

\subsection{Failure Modes of ZSP and JIT Architectures Under DDIL}
\label{sec:fm}

\textbf{Failure Mode 1, Policy Engine Unreachability (FM-1):} JIT access requires a request to reach a policy engine and receive a provisioning response before access proceeds. Under DDIL conditions the engine is unreachable, so access is denied regardless of the requester's legitimacy or the operation's criticality. For a maritime engineer needing propulsion control access during an open-ocean blackout, FM-1 means operational paralysis.

\textbf{Failure Mode 2, Credential Expiry Under Disconnection (FM-2):} ZSP architectures issue credentials with explicit expiry times, after which the credential is invalid and must be re-issued by the policy authority~\cite{r01}. Under DDIL conditions the issuer is unreachable, so any credential whose validity period is shorter than the disconnection window lapses with no way to renew it.

\textbf{Failure Mode 3, Credential Rotation Failure (FM-3):} PAM vaults that rotate credentials automatically, a practice vendor guidance recommends~\cite{r03}, push updated secrets to managed systems on a schedule. Under DDIL conditions, rotation pushes cannot reach disconnected nodes. Upon reconnection, the node's credential is invalid from the vault's perspective, and the node's local systems may be unable to authenticate to the vault to receive the new credential.

\textbf{Failure Mode 4, Audit Integrity Gap (FM-4):} PAM practice relies on monitoring and recording privileged sessions~\cite{r03}. Under DDIL conditions, audit records generated at disconnected nodes cannot be transmitted to the central audit authority in real time. OT security guidance such as NIST SP 800-82 recommends tracking and monitoring audit trails~\cite{r32}, which a disconnected node cannot support centrally until it reconnects.

\textbf{Failure Mode 5, Revocation Propagation Failure (FM-5):} Under DDIL conditions, revocation signals from the central policy authority cannot reach disconnected nodes. A compromised identity whose credentials have been revoked at the vault level retains valid, usable credentials at every disconnected node where those credentials were previously provisioned.

\subsection{Threat Model}
\label{sec:threat}

The failure modes enumerated in Section~\ref{sec:fm} define an adversarial surface.

\textbf{Threat Actor Classes:}
\begin{itemize}
\item \textbf{TA-1: Malicious Insider with Local Access:} An internal actor with legitimate physical or logical access to a disconnected node who exploits the reduced oversight of the disconnection period to exceed their authorized scope.
\item \textbf{TA-2: External Adversary Exploiting Disconnection:} An external actor who times an attack on a disconnected node to coincide with the DDIL condition, knowing that the node's connection to central security infrastructure is severed.
\item \textbf{TA-3: Third-Party Actor with Boundary Access:} A vendor or contractor with legitimate access to one trust domain who crosses into another undetected while disconnection degrades the mechanisms that enforce domain boundaries.
\item \textbf{TA-4: Supply Chain Attacker:} An actor who has pre-positioned malicious code, hardware implants, or compromised credentials within the node prior to deployment.
\end{itemize}

\textbf{Attack Vectors:}
\begin{itemize}
\item \textbf{AV-1: Local Privilege Escalation:} Exploitation of the locally-delegated authority of a Satellite PAM Node during disconnection to perform actions outside the scope of the delegation certificate.
\item \textbf{AV-2: Stale Credential Exploitation:} Use of credentials that have been revoked at the CVA level but remain valid at a disconnected SPN due to FM-5.
\item \textbf{AV-3: Audit Log Tampering:} Modification or deletion of locally-stored audit records during the disconnection period to obscure privileged actions before reconciliation.
\item \textbf{AV-4: Reconciliation Poisoning:} Injection of fabricated access events, credential assertions, or policy state into the reconciliation process at reconnection, causing the CVA to accept a false picture of what occurred during the disconnection period.
\item \textbf{AV-5: Physical Node Compromise:} Physical seizure or tampering with a Satellite PAM Node.
\end{itemize}

\textbf{Threat Model Scope Boundary:} The threat model excludes physical destruction of the SPN (treated as a node failure rather than an access governance event); compromise of the CVA itself; and attacks on the communications channel between SPN and CVA prior to disconnection or after reconnection (addressed by existing transport security mechanisms, which HALO assumes are in place).

\subsection{Requirements for a DDIL-Capable PAM Framework}
\label{sec:req}

From Sections~\ref{sec:fm} and~\ref{sec:threat}, I derive six requirements for a DDIL-capable PAM framework.

\textbf{R1: Offline-First Privilege Issuance and Enforcement:} The framework must issue and enforce privileged access decisions at a disconnected node without real-time contact with the central policy authority.

\textbf{R2: Time-Bounded Local Authority with Deterministic Expiration Semantics:} Locally-delegated authority must be bounded in scope and time, with time limits enforced at the node without an expiry signal from the central authority.

\textbf{R3: Tamper-Evident Audit Preservation Without Continuous Transmission:} The framework must generate and preserve audit records for all privileged access events occurring during disconnection in a form that is: (a)~locally accessible to authorized processes; (b)~protected against tampering by any party who might seek to obscure their actions before reconnection; and (c)~transmissible to the central authority upon reconnection in a form whose integrity can be verified.

\textbf{R4: Deterministic, Tamper-Evident Reconciliation Protocol:} The framework must specify a complete, deterministic protocol for re-establishing the central authority's control over a disconnected node upon reconnection, tamper-evident end to end so that it resists AV-4 (reconciliation poisoning).

\textbf{R5: Scope Containment Preventing Escalation During Local Autonomy:} The framework must enforce hard boundaries on the scope of authority that a disconnected node can exercise.

\textbf{R6: Generalizability Across DDIL Condition Types:} The framework must be architecturally valid across Type I, Type II, and Type III DDIL conditions without requiring a redesign for each type.

\section{The HALO Framework}
\label{sec:halo}

HALO is designed to support the six requirements derived in Section~\ref{sec:req} while preserving the essential security intent of ZSP and JIT architectures, within the limits set out in Section~\ref{sec:limits}.

\subsection{Architecture Overview}
\label{sec:arch}

HALO is a hierarchical PAM architecture comprising two classes of components: a Central Vault Authority (CVA) and one or more Satellite PAM Nodes (SPNs). The CVA is the root of trust for the entire HALO deployment. SPNs are distributed PAM nodes, deployed at or near the operational assets they govern, that operate autonomously under bounded delegated authority when connectivity to the CVA is unavailable. HALO is designed as an extension layer for existing PAM deployments, not a replacement.

The CVA delegates trust to its SPNs rather than replicating to them: an SPN holds not the CVA's full policy state but a scoped policy snapshot (Section~\ref{sec:predisc}) and a delegation certificate (a scoped, time-bounded authorization issued by the CVA) that grants the SPN the authority to make specific, bounded privilege decisions on the CVA's behalf during a defined disconnection window.

\textbf{Connectivity State Machine.} Each SPN operates according to a five-state connectivity state machine that governs its behavior at each phase of the DDIL cycle:
\begin{itemize}
\item \textbf{State S1: Connected:} The SPN has active, verified connectivity to the CVA. All privilege decisions are forwarded to the CVA for policy evaluation.
\item \textbf{State S2: Pre-Disconnect Staging:} The SPN has detected or anticipated an impending transition to disconnection (for example a scheduled departure, a known coverage gap, or an operational order). The CVA pushes a delegation certificate, a policy snapshot, and pre-staged credential sets to the SPN. The SPN transitions to S3 when the staging window ends or connectivity is lost, whichever comes first. Unplanned losses of connectivity skip S2 and transition directly from S1 to S3, invoking the emergency delegation protocol (Section~\ref{sec:emergency}).
\item \textbf{State S3: Disconnected (Local Autonomy):} The SPN is operating without CVA connectivity. All privilege decisions are made locally by the SPN within the scope defined by the delegation certificate. It cannot grant any privilege outside the delegation scope, cannot extend the delegation window, and cannot respond to revocation requests it has not received.
\item \textbf{State S3e: Expired (Failsafe):} The delegation window has expired and connectivity has not been restored. The SPN issues no new credentials, and only break-glass credentials (Section~\ref{sec:breakglass}) remain accessible. When connectivity returns, the SPN transitions to S4.
\item \textbf{State S4: Reconciling:} Connectivity to the CVA has been restored. The SPN executes the HALO reconciliation protocol (Section~\ref{sec:recon}) before resuming normal JIT operation. Upon successful reconciliation, the SPN transitions back to S1.
\end{itemize}

\subsection{Trust Delegation Model and Delegation Certificate Specification}
\label{sec:dc}

\subsubsection{Delegation Certificate Structure}

HALO delegation certificates are specified as X.509 certificates~\cite{r33} extended with HALO-specific fields encoded in the certificate extension mechanism. The base structure draws on the SPIFFE Verifiable Identity Document (SVID) framework~\cite{r34}. In this specification, MUST and MUST NOT mark absolute requirements. A HALO delegation certificate $\mathit{DC}(\mathit{CVA} \rightarrow \mathit{SPN}, W, \Sigma, \mathrm{E})$ is characterized by the following components:
\begin{itemize}
\item \textbf{Issuer:} The CVA's Distinguished Name (DN). The CVA signs the delegation certificate with its private key.
\item \textbf{Subject Alternative Name (URI):} The SPN's SPIFFE ID, carried as the certificate's single URI SAN as in an X.509-SVID~\cite{r34}. HALO uses the form \nolinkurl{spiffe://<trust-domain>/halo/spn/<spn-id>}, which names the SPN within the CVA's trust domain.
\item \textbf{Validity Window $W$:} An explicit notBefore and notAfter field pair defining the time window during which the delegation is valid. The SPN MUST enforce hard expiration at the notAfter time without requiring a signal from the CVA: this is the mechanism for R2 (time-bounded local authority with deterministic expiration). Under RFC 5280 the validity period runs from notBefore through notAfter, and path validation requires that it include the current time~\cite{r33}; the SPN applies the same check to its own delegation certificate, which is sound only if its local clock is trustworthy. The SPN therefore needs a tamper-protected real-time clock and a monotonic counter. It MUST refuse to issue credentials if time moves backwards and MUST log clock adjustments, and the safety margin on notAfter must cover the clock's maximum drift.
\item \textbf{Authority Scope $\Sigma$:} A structured extension encoding the set of privilege operations the SPN is authorized to perform during disconnection. Scope is defined as a set of tuples: $\{(\mathit{principal\_class}, \mathit{resource\_class}, \mathit{operation\_set}, \mathit{conditions})\}$. Operations not covered by $\Sigma$ MUST be denied by the SPN without exception. This is the mechanism for R5 (scope containment).
\item \textbf{Emergency Delegation Flag $\mathrm{E}$:} A boolean extension field indicating whether the SPN is authorized to invoke the emergency delegation protocol (Section~\ref{sec:emergency}) in the event of an unplanned disconnection.
\item \textbf{Audit Key Material:} The SPN's public audit verification key, with which the CVA verifies the SPN's signatures on the local audit log (Section~\ref{sec:audit}). The certificate is a public document and carries no secret; the audit seed of Section~\ref{sec:audit} is delivered separately over the staging channel.
\item \textbf{Reconciliation Nonce:} A cryptographically random value generated by the CVA at delegation time and embedded in the certificate. The SPN MUST include this nonce in the reconciliation handshake (Section~\ref{sec:recon}).
\end{itemize}

\subsubsection{Trust Chain and Scope Boundaries}

Trust flows one way, from CVA to SPN. Scope containment (R5) has two parts: $\Sigma$ in the delegation certificate sets the ceiling, and the SPN checks every JIT request against $\Sigma$ before issuing a credential, rejecting any that exceeds it. To address the privilege escalation threat (AV-1, Section~\ref{sec:threat}), HALO explicitly prohibits delegation certificate chaining during disconnection. An SPN operating in State S3 MUST NOT issue sub-delegation certificates to downstream nodes.

\subsection{Offline-First Privileged Credential Lifecycle}

\subsubsection{Pre-Disconnection Phase (State S1 $\rightarrow$ S2)}
\label{sec:predisc}

When a disconnection is anticipated, the CVA stages at the SPN what it needs to work autonomously:
\begin{itemize}
\item \textbf{Policy Snapshot:} The CVA transmits a signed snapshot of the subset of the current policy state relevant to the SPN's delegation scope. It includes identity and role mappings, credential templates for each allowed operation class, the revocation list, and compliance constraints, all for principals within scope.
\item \textbf{Pre-Staged Credential Sets:} For access scenarios that are fully predictable (scheduled maintenance windows, known autonomous agent operations), the CVA may pre-stage complete, time-bounded JIT credentials at the SPN.
\item \textbf{Credential Classes:} A credential in HALO is one of two things. For targets that can verify them, the SPN issues short-lived tokens or certificates. For legacy OT targets that accept only a password, the SPN brokers the session: it holds the target secret, injects it, and does not disclose it to the user. The second class is standing secret material at the node, bounded by the delegation scope and by the protection of the SPN's hardware.
\end{itemize}

\subsubsection{Disconnection Phase (State S3: Local Autonomy)}
\label{sec:disc}

\textbf{JIT Request Processing:} The SPN checks each JIT request against these criteria, in order: (a)~the requestor's identity material is valid and verifiable against the local policy snapshot; (b)~the requested operation and resource fall within the Authority Scope $\Sigma$; (c)~the requestor's identity does not appear on the local revocation list snapshot; (d)~the delegation certificate has not expired (enforced locally by wall-clock time against the notAfter field); and (e)~any conditional constraints in $\Sigma$ are satisfied. If all criteria are met, the SPN issues a local JIT credential bounded to the specific operation, for a duration not exceeding the shorter of the requested duration or the remaining delegation window. If any criterion fails, the request is denied and the denial is logged. Each requestor signs its access request with its own key and the SPN logs the signed request, so that the SPN cannot record a grant for a principal whose key it does not hold.

\textbf{Credential Expiration:} When a locally-issued JIT credential expires, the SPN revokes it locally without requiring a CVA signal.

\textbf{Delegation Window Expiration:} When the delegation certificate's notAfter time is reached, the SPN MUST cease issuing new credentials immediately. No session outlives the window, because no credential is issued for longer than the remaining delegation window. If connectivity has not been restored when the delegation window expires, the SPN transitions to State S3e (Section~\ref{sec:arch}), in which only pre-staged break-glass credentials (Section~\ref{sec:breakglass}) remain accessible.

\subsubsection{Tamper-Evident Local Audit Log}
\label{sec:audit}

The HALO local audit log is designed to support requirement R3 through a hash-chained, epoch-structured log design. Each epoch's entries are summarized by a Merkle tree, a structure that Crosby and Wallach use for tamper-evident logging~\cite{r35}; their scheme relies on auditors who receive the logger's commitments while it runs, which a disconnected SPN lacks (Section~\ref{sec:limits}). Each audit log entry $\mathit{LE}_i$ in the SPN's local log is structured as a tuple:
\begin{multline*}
\mathit{LE}_i = (\mathit{timestamp}_i, \mathit{principal\_id}_i, \mathit{resource\_id}_i,\\
\mathit{operation}_i, \mathit{outcome}_i, \mathit{credential\_id}_i, h_{i-1})
\end{multline*}
where $h_{i-1}$ is the cryptographic hash of the preceding log entry $\mathit{LE}_{i-1}$, forming a hash chain. The first entry in each delegation period uses the reconciliation nonce from the delegation certificate as $h_0$, cryptographically binding the log to the specific delegation instance. This is intended to resist log substitution attacks (AV-3) by parties who do not hold the audit signing key (Section~\ref{sec:limits}).

Log entries are grouped into epochs of configurable size or time duration. At the close of each epoch, the SPN computes a Merkle tree over all entries in the epoch, producing an epoch root hash that compactly represents the entire epoch's log content. Epoch roots are chained: the value signed for epoch $k$ is $R_k = H(R_{k-1} \parallel M_k \parallel k)$, where $M_k$ is the Merkle root of epoch $k$ and $R_0$ is the reconciliation nonce. The epoch root hash is signed by the SPN using its private audit key, whose public half is carried in the delegation certificate, and stored in tamper-resistant local storage alongside the epoch entries. This structure is intended to provide the following properties:
\begin{itemize}
\item \textbf{Tamper evidence for closed epochs:} Any tampering with entries committed before the most recent epoch boundary is detectable because the epoch root hash would not match. This holds only while the audit signing key is outside the adversary's control (Section~\ref{sec:limits}).
\item \textbf{Gap detection:} The CVA can detect whether any log epochs are missing from the audit package transmitted during reconciliation by verifying the hash chain continuity from the delegation nonce through all submitted epoch root hashes.
\item \textbf{Forward security:} To limit what an adversary who later takes control of the SPN can do, each entry also carries a message authentication code under a key that evolves as in Schneier and Kelsey~\cite{r27}. At staging the CVA and the SPN share a seed $A_0$, delivered over the staging channel and never placed in the certificate. After writing entry $i$ the SPN computes $A_{i+1} = H(A_i)$ and erases $A_i$. An adversary who takes the SPN after entry $t$ cannot recompute the authentication codes of entries before $t$, while the CVA, which holds $A_0$, can verify all of them. Ma and Tsudik show that a Schneier and Kelsey log remains open to truncation until it is closed~\cite{r28}. To make truncation detectable, the SPN writes a close record at reconciliation as the final entry authenticated under the evolving key, as Schneier and Kelsey do when closing a log~\cite{r27}, and each signed epoch root includes the value of a hardware monotonic counter. Forward-secure aggregate authentication is an alternative~\cite{r28}. Entries written after the compromise are not protected.
\end{itemize}

\subsubsection{Emergency Delegation Protocol}
\label{sec:emergency}

Unplanned disconnections occur without pre-staging. When an SPN in State S1 loses CVA connectivity without having completed the S2 staging process, the emergency delegation protocol activates if the Emergency Delegation Flag $\mathrm{E}$ was set in the SPN's most recently valid delegation certificate. Under the emergency protocol, the SPN operates under a reduced emergency scope $\Sigma_{\mathit{emergency}} \subset \Sigma$ for a reduced emergency window $W_{\mathit{emergency}}$. $\Sigma_{\mathit{emergency}}$ is fixed at deployment in the SPN's persistent configuration, not generated during the emergency, so that an adversary cannot manipulate it. The CVA re-signs $\Sigma_{\mathit{emergency}}$ at every reconciliation, so that it carries a version and an expiry. $W_{\mathit{emergency}}$ starts at a logged, counter-stamped link-lost event, and the total emergency time between reconciliations is capped. An adversary who can force a disconnection (TA-2) therefore gains at most $\Sigma_{\mathit{emergency}}$ for the capped time. $\Sigma_{\mathit{emergency}}$ covers only access whose denial would create an immediate safety risk or irreversible operational consequence. All emergency-phase access events are logged to the tamper-evident audit log with an emergency flag.

\subsubsection{Break-Glass Credentials}
\label{sec:breakglass}

Break-glass credentials are sealed, single-use secrets for a small set of safety-critical accounts, staged at the SPN in State S2. Releasing one requires approval by two people aboard, is logged with a break-glass flag, and forces rotation and review at reconciliation. They are a deliberate, bounded exception to zero standing privilege. Break-glass access control models treat such an override as controlled and attach obligations such as logging to it, and note that pre-staged emergency accounts are themselves a security threat~\cite{r29}; the two-person release, single use, and forced rotation above are meant to limit that threat.

\subsection{The Reconciliation Protocol}
\label{sec:recon}

In the reconciliation protocol the CVA re-establishes control over an SPN after disconnection, in six sequential phases, each of which must succeed before the next begins. Any phase failure causes the protocol to abort and the SPN to be quarantined pending manual review.

\textbf{Phase 1: Reconnection Handshake and Mutual Authentication.} Upon restoration of CVA-SPN connectivity, the SPN initiates the reconciliation handshake by presenting its delegation certificate to the CVA over a mutually-authenticated TLS channel. The SPN authenticates to this channel with a long-lived device identity key provisioned at deployment, separate from the delegation certificate, which may have expired. The CVA verifies:
\begin{itemize}
\item The delegation certificate's signature is valid under the CVA's signing key.
\item The SPIFFE ID in the delegation certificate's Subject Alternative Name matches the SPN's registered identity in the CVA's SPN registry.
\item The delegation certificate's reconciliation nonce has not been previously submitted in a prior reconciliation session.
\item The delegation certificate's notAfter has not been exceeded by an amount greater than the configured maximum reconnection grace period. Beyond that period the CVA still accepts the audit package through a late reconciliation path, with mandatory manual review before any new delegation is issued.
\end{itemize}
The SPN simultaneously verifies the CVA's identity using the CVA's certificate, which was embedded in the SPN's trust bundle at deployment.

\textbf{Phase 2: Audit Log Transmission and Integrity Verification.} The SPN transmits its audit package to the CVA. The audit package holds the signed epoch root hashes, in order, and the full log entries of every epoch for forensic review. The CVA verifies it as follows:
\begin{itemize}
\item The hash chain from the delegation nonce through all epoch root hashes is verified. Any gap or discontinuity in the chain indicates missing epochs and triggers phase failure.
\item Each epoch root hash is verified against the epoch's log entry data using the Merkle tree structure. Any mismatch indicates tampering with log content (AV-3) and triggers phase failure.
\item The SPN's signature on each epoch root hash is verified using the audit key material from the delegation certificate. Signature failure indicates either key compromise or log forgery and triggers phase failure.
\end{itemize}

\textbf{Phase 3: Credential Drift Detection and Resolution.} The CVA compares the SPN's credential state, as reported in the audit package, with its own:
\begin{itemize}
\item \textbf{Drift Case 1: Credentials expired at SPN but not yet at CVA:} No action required. The CVA notes the expiry events in its central audit log.
\item \textbf{Drift Case 2: Credentials issued by SPN during disconnection:} The CVA evaluates whether each locally-issued credential was within the SPN's delegation scope $\Sigma$ and matches a logged request signed by the requestor. Credentials within scope are logged and closed. Credentials outside scope indicate an SPN policy violation and trigger a security incident report.
\item \textbf{Drift Case 3: CVA-side rotation events not received by SPN:} For credentials the CVA rotated during disconnection, it pushes the current values to the SPN, superseding stale pre-staged values.
\end{itemize}

\textbf{Phase 4: Revocation Propagation.} The CVA transmits the full current revocation state for the SPN's scope, including all revocation events that occurred during the disconnection period. If a principal granted credentials during disconnection has been revoked, the CVA raises a security incident report for that principal's access events.

\textbf{Phase 5: Policy Delta Synchronization.} The CVA sends the SPN a signed delta of the policy changes made since the snapshot, which the SPN applies.

\textbf{Phase 6: Delegation Certificate Renewal and Transition to S1.} Upon successful completion of Phases 1--5, the CVA issues a fresh delegation certificate for the SPN's next anticipated disconnection window and transitions the SPN back to State S1. If the SPN reached State S3e (delegation window expired before reconnection), the CVA must explicitly re-authorize the SPN before it can resume privilege issuance.

\subsection{Security Properties}

Sections~\ref{sec:arch} to~\ref{sec:recon} state which mechanism is designed to support each of the requirements R1 to R5. These are informal design arguments; they have not been formally verified or tested (Section~\ref{sec:limits}). R6 (generalizability across DDIL types) is not shown here, because only the Type I maritime case is developed in this paper.

\textbf{ZSP Intent Preservation:} I argue that HALO preserves the essential security intent of ZSP under DDIL conditions. HALO's SPN issues credentials that are ephemeral (bounded by the JIT session duration), scoped (bounded by $\Sigma$), and time-bounded (bounded by the delegation window and the credential validity period). The degradations relative to full ZSP are the standing secret material held for brokered sessions and break-glass use (Sections~\ref{sec:predisc} and~\ref{sec:breakglass}), and that the revocation state used for evaluation during disconnection may be stale (Section~\ref{sec:limits}).

\section{Use Case: Maritime Shipboard IoT and OT Governance}
\label{sec:usecase}

\subsection{Environment Characterization}
\label{sec:env}

Contemporary ships are converged IT/OT environments. They integrate networked navigation systems (Electronic Chart Display and Information System (ECDIS), Automatic Identification System (AIS), and Global Navigation Satellite System (GNSS)), propulsion, machinery management and power control systems, cargo management systems, emissions monitoring, passenger servicing and management systems, and satellite communication equipment~\cite{r13,r15}. Integrating historically stand-alone systems offers gains in operations, cost, and safety, but the connectivity it relies on also increases the attack surface~\cite{r15}.

The connectivity profile of a commercial maritime vessel is defined by three overlapping states. When in port or near coastal infrastructure, the vessel may have access to terrestrial cellular broadband, which in many countries reaches only about 20 to 25~km from shore~\cite{r36}. At sea within very small aperture terminal (VSAT) coverage, the vessel has satellite communications, with some providers offering on-board data rates up to a few tens of Mbps~\cite{r36}. In open-ocean transit, the satellite link is not guaranteed: satellite-based networks can have blind zones, low-Earth-orbit coverage varies in time and space, and a vessel's data may be dropped or interrupted by a bad connection~\cite{r36}. Industry guidance lists loss of essential connectivity with the shore among the cyber incidents that onboard contingency plans should address~\cite{r15}. When the link is lost for environmental reasons, the result is a Type I DDIL condition.

The privileged access population onboard a modern vessel includes: vessel engineers and officers requiring access to propulsion, navigation, and safety-critical control systems; third-party maintenance vendors who board during port calls and may require access to systems that must subsequently be maintained at sea; automated monitoring and control agents executing scheduled maintenance, environmental compliance, and safety functions; and shore-based operations center staff who connect remotely for vessel management and diagnostic purposes~\cite{r15}. Under open-ocean DDIL conditions, standard ZSP/JIT architecture can block all of them.

The IMO MSC-FAL.1/Circ.3 recommends access control measures such as unique credentials and separate user and privileged accounts, but provides no architectural mechanism for enforcing them when the vessel is beyond reach of shore-based security infrastructure~\cite{r14}.

\subsection{HALO Deployment Architecture for Maritime}

In the maritime HALO deployment, the CVA is hosted at the operator's shore-based operations center or a managed security operations center acting for it. It holds the identity registry for shipboard principals, manages their privileged credentials, and is the reconciliation authority for the vessel's SPN. It connects to the operator's enterprise identity and access management (IAM), including HR-driven onboarding and offboarding, and to its security information and event management (SIEM) system for audit aggregation.

The Satellite PAM Node (SPN) is deployed as a hardened appliance in its own security management zone, between the administrative IT systems and the operational OT systems, with security requirements at least as strict as those of the most protected zone it serves and an enforcement point on each conduit. This placement positions the SPN as the privilege authority for both IT and OT access, while the segmentation into security zones that IACS UR E26 requires~\cite{r18} is intended to force all privileged cross-zone access through the SPN's access enforcement points.

The delegation lifecycle is mapped to the voyage schedule. Before departure, while the vessel is in port with reliable connectivity, the CVA executes State S2 pre-staging, issuing a delegation certificate covering the anticipated duration of the voyage (the notAfter field set to the expected next port of call plus a safety margin). The Authority Scope $\Sigma$ is configured to cover the full range of privileged operations that may be required at sea.

When connectivity to shore returns, whether at sea or on arrival in port, the SPN initiates the HALO reconciliation protocol (Section~\ref{sec:recon}). It transmits the voyage's audit log to the CVA, resolves any credential drift, and receives propagated revocations and policy updates before the next voyage departs.

\textbf{Security Zone Mapping.} IACS UR E26 requires on-board computer based systems to be grouped into security zones, each a collection of systems that meet the same security requirements, with safety functions in separate zones and navigation systems kept apart from machinery systems. Its zones and conduit diagram shows the network communication between zones (conduits)~\cite{r18}. NIST SP 800-82 likewise recommends grouping components into levels, tiers, or zones and controlling communication between them with isolation devices~\cite{r32}. In HALO, the SPN's enforcement points sit on these conduits and enforce access for all privileged traffic from the administrative zone into the safety-critical OT zones. Table~\ref{tab:zones} maps the HALO components to an illustrative set of security zones.

\begin{table*}
\caption{HALO Maritime Deployment, Security Zone Mapping (illustrative zones and relative protection levels assigned by the author)}
\label{tab:zones}
\small
\begin{tabularx}{\textwidth}{lXlX}
\toprule
Security Zone & Systems & Protection Level & HALO Role \\
\midrule
Safety Zone & Propulsion, steering, fire suppression & Highest & SPN enforces privileged access across conduit \\
Navigation Zone & ECDIS, AIS, GNSS, radar & High & SPN enforces privileged access across conduit \\
Engineering Zone & Machinery monitoring, heating, ventilation, and air conditioning (HVAC), ballast & Medium & SPN enforces JIT credential issuance \\
Administrative Zone & IT systems, passenger management & Lower & SPN enforces JIT credential issuance. The SPN itself sits in a separate security management zone (highest) \\
Shore-Based Operations & CVA, enterprise IAM, SIEM & N/A (ashore) & CVA authority root \\
\bottomrule
\end{tabularx}
\end{table*}

\subsection{Representative Privilege Scenarios}

\textbf{Scenario A: Chief Engineer, Propulsion Control During Open-Ocean Communications Blackout.} A vessel is 48 hours into a transatlantic crossing when bad weather makes its VSAT link unusable. The chief engineer needs the propulsion control system's administrative interface to diagnose a reported shaft seal anomaly. Standard ZSP/JIT cannot grant this, because the policy engine is unreachable.

Under HALO, the SPN in State S3 runs the checks of Section~\ref{sec:disc} and issues a time-bounded JIT credential scoped to read and diagnostics operations on the propulsion control administrative interface, for two hours. All access events are logged locally and sent to the CVA at reconciliation.

\textbf{Scenario B: Third-Party Vendor, Pre-Staged Maintenance Credentials.} A radar vendor will send a technician aboard for diagnostic work during a voyage. During staging, the CVA pre-stages a time-bounded JIT credential scoped to the radar's maintenance interface, valid for 12 hours on the second day of the voyage. The credential is stored encrypted at the SPN and only decryptable by the vendor's identity material.

At sea, the technician presents their identity material on the ship's network and receives the credential from the SPN without CVA connectivity. It expires at the end of the window, and the session is logged and sent to the CVA at reconciliation.

\textbf{Scenario C: Automated IoT Agent, Delegated Machine Identity Operation.} An environmental compliance monitoring agent runs continuously on the vessel's IoT infrastructure, sampling fuel consumption, emissions, and ballast water treatment system status for regulatory reporting. It needs periodic privileged access to the treatment system's configuration interface. Under HALO its machine identity is registered at the CVA and included in $\Sigma$ as a non-human principal, and the SPN issues it short-lived credentials on schedule during disconnection, logging each issuance and access.

\subsection{Maritime Compliance Mapping}

\textbf{IMO MSC-FAL.1/Circ.3~\cite{r14}:} The IMO guidance, a set of high-level recommendations, advises operators to assign unique credentials for all users, to separate user and privileged accounts, and to collect and securely store logs. HALO's SPN is designed to enforce these measures during disconnection, and its audit log and reconciliation protocol (Sections~\ref{sec:audit} and~\ref{sec:recon}) to provide a verifiable trail of all access events.

\textbf{IEC 62443-3-3 requirements selected in IACS UR E27~\cite{r19}:} The security capabilities that E27 requires of on-board systems are based on selected requirements of IEC 62443-3-3, which E27 cites by System Requirement (SR) number. HALO's SPN is designed to support SR 1.1 (Human User Identification and Authentication). The delegation certificate's scope containment is designed to support SR 2.1 (Authorization Enforcement). The tamper-evident audit log is designed to support SR 2.8 (Auditable Events), and its transmission at reconciliation, for read-only review at the CVA, is designed to support SR 6.1 (Audit Log Accessibility).

\textbf{IACS UR E26 and E27~\cite{r18,r19}:} For ships contracted for construction on or after 1 July 2024, E26 requires least privilege for human users, limited account lifetimes, and logging of remote access events, and E27 requires on-board systems to identify and authenticate human users and to enforce authorizations according to least privilege. HALO's JIT issuance at the SPN is designed to support the E26 provision that raised privileges be restricted to the moments when they are needed, during the periods when the ship cannot reach shore.

\section{Discussion}

\subsection{Limitations}
\label{sec:limits}

\textbf{No Empirical Evaluation.} HALO is presented as a design. It has not been implemented, measured, or deployed, and the maritime use case in Section~\ref{sec:usecase} is an illustrative scenario, not a case study.

\textbf{SPN Hardware Integrity Assumption.} HALO assumes that the SPN's hardware is not physically compromised during disconnection; its physical security is a prerequisite that lies outside the access governance layer.

\textbf{Audit Log Integrity Under SPN Compromise.} The epoch root hashes of the local audit log are signed with audit key material held at the SPN. An adversary who controls the SPN, and with it that key, could rebuild the hash chain from the reconciliation nonce and re-sign it, or truncate the most recent entries. The tamper-evidence properties of Section~\ref{sec:audit} therefore hold only against parties who do not control the audit signing key. The forward-secure key evolution of Section~\ref{sec:audit} is intended to narrow this gap to entries written after the compromise, which the design does not protect.

\textbf{Pre-Delegation Scope Knowability.} HALO assumes that the privileged operations needed during disconnection can be anticipated and encoded in $\Sigma$ beforehand. Where they cannot, scope containment (R5) produces the failure it is meant to prevent: an operator needing critical access that the SPN cannot grant.

\textbf{Stale Revocation State.} The SPN's revocation snapshot misses revocations made after it was taken. In the worst case, a malicious insider revoked during a DDIL period keeps access at the SPN until reconnection and Phase 4 of the reconciliation protocol.

\textbf{Formal Verification Absence.} The reconciliation protocol's tamper-evidence properties would benefit from formal verification using a protocol verification tool. Without it, subtle protocol flaws, particularly in the Phase 1 handshake and Phase 2 integrity checks, cannot be ruled out.

\textbf{Known Open Design Issues.} Several parts of the design are not yet consistent or complete. The threat model lists insiders with physical access, supply chain implants, and node seizure (TA-1, TA-4, AV-5), yet the design assumes intact SPN hardware; a later version should define a hardware trusted base or move these threats out of scope. Rotation of in-scope target secrets during the delegation window is not specified, and Drift Case 3 assumes the CVA can rotate secrets on targets it cannot reach. Connectivity is modeled as on or off, so a link that flaps is not handled, and a reconciliation that drops part-way has no resume rule. Any phase failure quarantines the SPN, so a single corrupted log entry could cut privileged access to safety-critical systems; graded outcomes are needed. The certificate profile is open: whether the delegation certificate is a constrained intermediate CA certificate or a leaf with a separate token format, and why it is preferred to a proxy or attribute certificate~\cite{r21,r22}. A delegation can be revoked only by expiry. Where several SPNs serve one vessel, no SPN sees what another has granted. R6 is kept as a requirement but is not shown.

\subsection{Other DDIL Domains and Future Work}

This paper develops HALO for one domain. Space assets operating between ground station contact windows (Type II) and military IoT systems in contested environments (Type III) may face the same failure modes. Offshore oil and gas platforms, wind farm installations, and remote industrial IoT appear to share the maritime domain's Type I DDIL characteristics. The architecture may extend to these domains, but this paper does not show that it does. Each would need its own instantiation, and multi-organization deployments would need a multi-CVA federation model that is not specified here. These are left to future work.

\section{Conclusion}

HALO proposes a design to address a foundational gap in modern Privileged Access Management: the assumption of continuous connectivity to a central policy authority.

I analyzed the specific failure modes of ZSP and JIT architectures under DDIL conditions and identified five structural breakdowns. The HALO framework offers an architectural response to this gap. Its Central Vault Authority and Satellite PAM Node hierarchy, connected by a delegation certificate, is designed to provide ZSP-aligned privileged access governance as an offline-first capability rather than a network-dependent service. The framework has not yet been implemented or evaluated (Section~\ref{sec:limits}).

The next steps are a prototype implementation, formal verification of the reconciliation protocol, and resolution of the open issues in Section~\ref{sec:limits}.

\section*{Declaration of AI Use}
I used Claude (Anthropic; Claude Opus and Claude Fable models), an AI assistant, as a research assistant while preparing this article. I used it to talk through and test my arguments, to help locate and check sources, and to edit for clarity and length, which I then revised. The research questions, arguments, framework and conclusions are my own and draw on my professional experience in identity and access security. I checked every citation and factual claim against its original source, and I take full responsibility for the content of this article.

\section*{Funding}
This work received no external funding.

\section*{Competing Interests}
The author declares no competing interests.

\bibliographystyle{ACM-Reference-Format}
\bibliography{references}

@online{r01,
  author = {{Cloud Security Alliance}},
  title = {Killing Standing Privileges: Why Just-in-Time Access Is the Future of {PAM}},
  organization = {Cloud Security Alliance},
  year = {2025},
  month = dec,
  day = {4},
  url = {https://cloudsecurityalliance.org/blog/2025/12/04/killing-standing-privileges-why-just-in-time-access-is-the-future-of-pam}
}

@online{r02,
  author = {{Palo Alto Networks}},
  title = {What Is Zero Standing Privileges ({ZSP})?},
  organization = {Palo Alto Networks},
  lastaccessed = {December 24, 2026},
  url = {https://www.paloaltonetworks.com/cyberpedia/zero-standing-privileges}
}

@online{r03,
  author = {{BeyondTrust}},
  title = {What Is Privileged Access Management ({PAM})?},
  organization = {BeyondTrust Corp.},
  lastaccessed = {December 24, 2026},
  url = {https://www.beyondtrust.com/resources/glossary/privileged-access-management-pam}
}

@article{r04,
  author = {D. F. Ferraiolo and R. Sandhu and S. Gavrila and D. R. Kuhn and R. Chandramouli},
  title = {Proposed {NIST} Standard for Role-Based Access Control},
  journal = {ACM Transactions on Information and System Security},
  volume = {4},
  number = {3},
  pages = {224--274},
  year = {2001},
  month = aug,
  doi = {10.1145/501978.501980}
}

@techreport{r05,
  author = {J. Kindervag},
  title = {No More Chewy Centers: Introducing the Zero Trust Model of Information Security},
  institution = {Forrester Research},
  address = {Cambridge, MA, USA},
  type = {Report},
  year = {2010},
  month = sep,
  url = {https://media.paloaltonetworks.com/documents/Forrester-No-More-Chewy-Centers.pdf}
}

@techreport{r06,
  author = {S. Rose and O. Borchert and S. Mitchell and S. Connelly},
  title = {Zero Trust Architecture},
  institution = {National Institute of Standards and Technology},
  address = {Gaithersburg, MD, USA},
  type = {NIST Special Publication},
  number = {800-207},
  year = {2020},
  month = aug,
  doi = {10.6028/NIST.SP.800-207}
}

@article{r07,
  author = {K. Ragothaman and Y. Wang and B. Rimal and M. Lawrence},
  title = {Access Control for {IoT}: A Survey of Existing Research, Dynamic Policies and Future Directions},
  journal = {Sensors},
  volume = {23},
  number = {4},
  articleno = {1805},
  year = {2023},
  month = feb,
  doi = {10.3390/s23041805}
}

@article{r08,
  author = {M. Jarosz and K. Wrona and Z. Zieli{\'n}ski},
  title = {Distributed Ledger-Based Authentication and Authorization of {IoT} Devices in Federated Environments},
  journal = {Electronics},
  volume = {13},
  number = {19},
  articleno = {3932},
  year = {2024},
  month = oct,
  doi = {10.3390/electronics13193932}
}

@online{r09,
  author = {J. Tullman-Botzer},
  title = {Does Privileged Access Management ({PAM}) Meet {OT} Security Needs?},
  organization = {Cyolo Ltd.},
  year = {2024},
  month = aug,
  day = {19},
  url = {https://cyolo.io/blog/does-privileged-access-management-pam-meet-ot-security-needs}
}

@online{r10,
  author = {{Xona Systems}},
  title = {Privileged Access Management ({PAM})},
  organization = {Xona Systems, Inc.},
  lastaccessed = {December 24, 2026},
  url = {https://www.xonasystems.com/glossary/privileged-access-management/}
}

@online{r11,
  author = {R. Laster},
  title = {Redefining {PAM} to Secure {OT} and {IoT} Devices},
  organization = {CyberArk Software Ltd.},
  year = {2024},
  month = feb,
  day = {6},
  url = {https://web.archive.org/web/20260513072417/https://www.cyberark.com/resources/blog/redefining-pam-to-secure-ot-and-iot-devices}
}

@inproceedings{r12,
  author = {S. Rizvi and A. Kurtz and J. Pfeffer and M. Rizvi},
  title = {Securing the Internet of Things ({IoT}): A Security Taxonomy for {IoT}},
  booktitle = {2018 17th IEEE International Conference on Trust, Security and Privacy in Computing and Communications/12th IEEE International Conference on Big Data Science and Engineering (TrustCom/BigDataSE)},
  publisher = {IEEE},
  address = {New York, NY, USA},
  pages = {163--168},
  year = {2018},
  doi = {10.1109/TrustCom/BigDataSE.2018.00034}
}

@article{r13,
  author = {M. A. {Ben Farah} and E. Ukwandu and H. Hindy and D. Brosset and M. Bures and I. Andonovic and X. Bellekens},
  title = {Cyber Security in the Maritime Industry: A Systematic Survey of Recent Advances and Future Trends},
  journal = {Information},
  volume = {13},
  number = {1},
  articleno = {22},
  year = {2022},
  month = jan,
  doi = {10.3390/info13010022}
}

@techreport{r14,
  author = {{International Maritime Organization}},
  title = {Guidelines on Maritime Cyber Risk Management},
  institution = {International Maritime Organization},
  address = {London, UK},
  type = {MSC-FAL.1/Circ.3/Rev.4},
  year = {2026},
  month = may,
  day = {28},
  url = {https://wwwcdn.imo.org/localresources/en/OurWork/Facilitation/FAL%20related%20nonmandatory%20documents/MSC-FAL.1-Circ.3-Rev.4.pdf}
}

@techreport{r15,
  author = {{BIMCO} and {Class NK} and {Columbia Shipmanagement Cyprus} and {Chamber of Shipping of America} and {Cygnus Technologies} and {Digital Container Shipping Association} and {INTERMANAGER} and {INTERCARGO} and {INTERTANKO} and {International Chamber of Shipping} and {International Marine Contractors Association} and {International Union of Marine Insurance} and {Maersk} and {MTS-ISAC} and {NORMA Cyber} and {OCIMF} and {Sybass} and {Templar Executives} and {World Shipping Council}},
  title = {The Guidelines on Cyber Security Onboard Ships},
  institution = {BIMCO},
  address = {Copenhagen, Denmark},
  type = {Version},
  number = {5},
  year = {2024},
  month = nov,
  url = {https://bimco.org/media/s4ddrsfe/2024-11-14-guidelines_on_cyber_security-v5-final.pdf}
}

@article{r16,
  author = {V. Bolbot and K. Kulkarni and P. Brunou and O. {Valdez Banda} and M. Musharraf},
  title = {Developments and Research Directions in Maritime Cybersecurity: A Systematic Literature Review and Bibliometric Analysis},
  journal = {International Journal of Critical Infrastructure Protection},
  volume = {39},
  articleno = {100571},
  year = {2022},
  month = dec,
  doi = {10.1016/j.ijcip.2022.100571}
}

@article{r17,
  author = {I. Progoulakis and P. Rohmeyer and N. Nikitakos},
  title = {Cyber Physical Systems Security for Maritime Assets},
  journal = {Journal of Marine Science and Engineering},
  volume = {9},
  number = {12},
  articleno = {1384},
  year = {2021},
  month = dec,
  doi = {10.3390/jmse9121384}
}

@techreport{r18,
  author = {{International Association of Classification Societies}},
  title = {Cyber Resilience of Ships},
  institution = {International Association of Classification Societies},
  address = {London, UK},
  type = {IACS Unified Requirement E26, Rev. 1},
  year = {2023},
  month = nov,
  url = {https://iacs.s3.af-south-1.amazonaws.com/wp-content/uploads/2022/02/04140503/UR-E26-Rev.1-Nov-2023-CR.pdf}
}

@techreport{r19,
  author = {{International Association of Classification Societies}},
  title = {Cyber Resilience of On-Board Systems and Equipment},
  institution = {International Association of Classification Societies},
  address = {London, UK},
  type = {IACS Unified Requirement E27, Rev. 1},
  year = {2023},
  month = sep,
  url = {https://iacs.s3.af-south-1.amazonaws.com/wp-content/uploads/2022/05/29103853/UR-E27-Rev.1-Sep-2023-CLN.pdf}
}

@techreport{r20,
  author = {C. Ellison and B. Frantz and B. Lampson and R. Rivest and B. Thomas and T. Ylonen},
  title = {{SPKI} Certificate Theory},
  institution = {IETF},
  type = {RFC},
  number = {2693},
  year = {1999},
  month = sep,
  url = {https://www.rfc-editor.org/rfc/rfc2693}
}

@techreport{r21,
  author = {S. Tuecke and V. Welch and D. Engert and L. Pearlman and M. Thompson},
  title = {Internet {X.509} Public Key Infrastructure ({PKI}) Proxy Certificate Profile},
  institution = {IETF},
  type = {RFC},
  number = {3820},
  year = {2004},
  month = jun,
  url = {https://www.rfc-editor.org/rfc/rfc3820}
}

@techreport{r22,
  author = {S. Farrell and R. Housley and S. Turner},
  title = {An Internet Attribute Certificate Profile for Authorization},
  institution = {IETF},
  type = {RFC},
  number = {5755},
  year = {2010},
  month = jan,
  url = {https://www.rfc-editor.org/rfc/rfc5755}
}

@inproceedings{r23,
  author = {A. Birgisson and J. G. Politz and {\'U}. Erlingsson and A. Taly and M. Vrable and M. Lentczner},
  title = {Macaroons: Cookies with Contextual Caveats for Decentralized Authorization in the Cloud},
  booktitle = {Proceedings of the Network and Distributed System Security Symposium (NDSS)},
  address = {San Diego, CA, USA},
  year = {2014},
  month = feb,
  doi = {10.14722/ndss.2014.23212}
}

@techreport{r24,
  author = {L. Seitz and G. Selander and E. Wahlstroem and S. Erdtman and H. Tschofenig},
  title = {Authentication and Authorization for Constrained Environments Using the {OAuth} 2.0 Framework ({ACE-OAuth})},
  institution = {IETF},
  type = {RFC},
  number = {9200},
  year = {2022},
  month = aug,
  url = {https://www.rfc-editor.org/rfc/rfc9200}
}

@article{r25,
  author = {J. J. Kistler and M. Satyanarayanan},
  title = {Disconnected Operation in the {Coda} File System},
  journal = {ACM Transactions on Computer Systems},
  volume = {10},
  number = {1},
  pages = {3--25},
  year = {1992},
  month = feb,
  doi = {10.1145/146941.146942}
}

@inproceedings{r26,
  author = {D. B. Terry and M. M. Theimer and K. Petersen and A. J. Demers and M. J. Spreitzer and C. H. Hauser},
  title = {Managing Update Conflicts in {Bayou}, a Weakly Connected Replicated Storage System},
  booktitle = {Proceedings of the 15th ACM Symposium on Operating Systems Principles (SOSP)},
  address = {Copper Mountain, CO, USA},
  pages = {172--182},
  year = {1995},
  month = dec,
  doi = {10.1145/224056.224070}
}

@article{r27,
  author = {B. Schneier and J. Kelsey},
  title = {Secure Audit Logs to Support Computer Forensics},
  journal = {ACM Transactions on Information and System Security},
  volume = {2},
  number = {2},
  pages = {159--176},
  year = {1999},
  month = may,
  doi = {10.1145/317087.317089}
}

@article{r28,
  author = {D. Ma and G. Tsudik},
  title = {A New Approach to Secure Logging},
  journal = {ACM Transactions on Storage},
  volume = {5},
  number = {1},
  pages = {1--21},
  year = {2009},
  month = mar,
  doi = {10.1145/1502777.1502779}
}

@inproceedings{r29,
  author = {A. D. Brucker and H. Petritsch},
  title = {Extending Access Control Models with Break-Glass},
  booktitle = {Proceedings of the 14th ACM Symposium on Access Control Models and Technologies (SACMAT)},
  address = {Stresa, Italy},
  pages = {197--206},
  year = {2009},
  month = jun,
  doi = {10.1145/1542207.1542239}
}

@techreport{r30,
  author = {{Joint Chiefs of Staff}},
  title = {Joint Concept for Command and Control of the Joint Aerial Layer Network},
  institution = {Joint Chiefs of Staff},
  address = {Washington, DC, USA},
  type = {Joint Concept},
  year = {2015},
  month = mar,
  day = {20},
  url = {https://www.jcs.mil/Portals/36/Documents/Doctrine/concepts/joint_concept_aerial_layer_network.pdf}
}

@techreport{r31,
  author = {{Joint Chiefs of Staff}},
  title = {Joint Electromagnetic Spectrum Operations},
  institution = {Joint Chiefs of Staff},
  address = {Washington, DC, USA},
  type = {Joint Publication},
  number = {3-85},
  year = {2020},
  month = may,
  day = {22},
  url = {https://irp.fas.org/doddir/dod/jp3_85.pdf}
}

@techreport{r32,
  author = {K. Stouffer and M. Pease and C. Y. Tang and T. Zimmerman and V. Pillitteri and S. Lightman and A. Hahn and S. Saravia and A. Sherule and M. Thompson},
  title = {Guide to Operational Technology ({OT}) Security},
  institution = {National Institute of Standards and Technology},
  address = {Gaithersburg, MD, USA},
  type = {NIST Special Publication},
  number = {800-82 Rev. 3},
  year = {2023},
  month = sep,
  doi = {10.6028/NIST.SP.800-82r3}
}

@techreport{r33,
  author = {D. Cooper and S. Santesson and S. Farrell and S. Boeyen and R. Housley and W. Polk},
  title = {Internet {X.509} Public Key Infrastructure Certificate and Certificate Revocation List ({CRL}) Profile},
  institution = {IETF},
  type = {RFC},
  number = {5280},
  year = {2008},
  month = may,
  url = {https://www.rfc-editor.org/rfc/rfc5280}
}

@online{r34,
  author = {{SPIFFE Project}},
  title = {The {X.509} {SPIFFE} Verifiable Identity Document},
  organization = {SPIFFE standards},
  lastaccessed = {December 24, 2026},
  url = {https://github.com/spiffe/spiffe/blob/main/standards/X509-SVID.md}
}

@inproceedings{r35,
  author = {S. A. Crosby and D. S. Wallach},
  title = {Efficient Data Structures for Tamper-Evident Logging},
  booktitle = {Proceedings of the 18th USENIX Security Symposium},
  address = {Montreal, QC, Canada},
  year = {2009},
  month = aug,
  url = {https://static.usenix.org/event/sec09/tech/full_papers/crosby.pdf}
}

@article{r36,
  author = {F. S. Alqurashi and A. Trichili and N. Saeed and B. S. Ooi and M.-S. Alouini},
  title = {Maritime Communications: A Survey on Enabling Technologies, Opportunities, and Challenges},
  journal = {IEEE Internet of Things Journal},
  volume = {10},
  number = {4},
  pages = {3525--3547},
  year = {2023},
  month = feb,
  doi = {10.1109/JIOT.2022.3219674}
}

\end{document}